\documentclass[a4paper,11pt]{article}
\makeatletter
\gdef\@fpheader{}

\newcommand{\Ai}{\operatorname{Ai}}
\newcommand{\ii}{\mathrm i}
\newcommand{\ee}{\mathrm e}
\newcommand{\dd}{\mathrm d}

\newcommand{\cP}{\mathcal P}

\newif\ifnotoc\notocfalse
\newif\ifemailadd\emailaddfalse
\newif\iftoccontinuous\toccontinuousfalse
\newif\ifnatbibsort\natbibsorttrue

\relax

\RequirePackage{amsmath}
\RequirePackage{amssymb}
\RequirePackage{epsfig}
\RequirePackage{graphicx}
\ifnatbibsort\RequirePackage[numbers,sort&compress]{natbib}\else\RequirePackage[numbers,compress]{natbib}\fi
\RequirePackage[colorlinks=true
  ,urlcolor=blue
  ,anchorcolor=blue
  ,citecolor=blue
  ,filecolor=blue
  ,linkcolor=blue
  ,menucolor=blue
  ,pagecolor=blue
  ,linktocpage=true
  ,pdfproducer=medialab
  ,pdfa=true
]{hyperref}

\def\@subheader{\@empty}
\def\@keywords{\@empty}
\def\@abstract{\@empty}
\def\@xtum{\@empty}
\def\@dedicated{\@empty}
\def\@arxivnumber{\@empty}
\def\@collaboration{\@empty}
\def\@collaborationImg{\@empty}
\def\@proceeding{\@empty}
\def\@preprint{\@empty}

\newcommand{\subheader}[1]{\gdef\@subheader{#1}}
\newcommand{\keywords}[1]{\if!\@keywords!\gdef\@keywords{#1}\else%
\PackageWarningNoLine{\jname}{Keywords already defined.\MessageBreak Ignoring last definition.}\fi}
\renewcommand{\abstract}[1]{\gdef\@abstract{#1}}
\newcommand{\dedicated}[1]{\gdef\@dedicated{#1}}
\newcommand{\arxivnumber}[1]{\gdef\@arxivnumber{#1}}
\newcommand{\proceeding}[1]{\gdef\@proceeding{#1}}
\newcommand{\xtumfont}[1]{\textsc{#1}}
\newcommand{\correctionref}[3]{\gdef\@xtum{\xtumfont{#1} \href{#2}{#3}}}

\newcommand\preprint[1]{\gdef\@preprint{\hfill #1}}

\newcommand\note[2][]{%
\if!#1!%
\stepcounter{footnote}\footnotetext{#2}%
\else%
{\renewcommand\thefootnote{#1}%
\footnotetext{#2}}%
\fi}

\newtoks\auth@toks
\renewcommand{\author}[2][]{%
  \if!#1!%
    \auth@toks=\expandafter{\the\auth@toks#2\ }%
  \else
    \auth@toks=\expandafter{\the\auth@toks#2$^{#1}$\ }%
  \fi
}

\newtoks\affil@toks\newif\ifaffil\affilfalse
\newcommand{\affiliation}[2][]{%
\affiltrue
  \if!#1!%
    \affil@toks=\expandafter{\the\affil@toks{\item[]#2}}%
  \else
    \affil@toks=\expandafter{\the\affil@toks{\item[$^{#1}$]#2}}%
  \fi
}

\newtoks\email@toks\newcounter{email@counter}%
\newcommand{\emailAdd}[1]{%
\emailaddtrue%
\ifnum\theemail@counter>0\email@toks=\expandafter{\the\email@toks, \@email{#1}}%
\else\email@toks=\expandafter{\the\email@toks\@email{#1}}%
\fi\stepcounter{email@counter}}
\newcommand{\@email}[1]{\href{mailto:#1}{\tt #1}}

\newcommand*\collaboration[1]{\gdef\@collaboration{#1}}
\newcommand*\collaborationImg[2][]{\gdef\@collaborationImg{#2}}

\newcommand\afterLogoSpace{\smallskip}
\newcommand\afterSubheaderSpace{\vskip3pt plus 2pt minus 1pt}
\newcommand\afterProceedingsSpace{\vskip21pt plus0.4fil minus15pt}
\newcommand\afterTitleSpace{\vskip23pt plus0.06fil minus13pt}
\newcommand\afterRuleSpace{\vskip23pt plus0.06fil minus13pt}
\newcommand\afterCollaborationSpace{\vskip3pt plus 2pt minus 1pt}
\newcommand\afterCollaborationImgSpace{\vskip3pt plus 2pt minus 1pt}
\newcommand\afterAuthorSpace{\vskip5pt plus4pt minus4pt}
\newcommand\afterAffiliationSpace{\vskip3pt plus3pt}
\newcommand\afterEmailSpace{\vskip16pt plus9pt minus10pt\filbreak}
\newcommand\afterXtumSpace{\par\bigskip}
\newcommand\afterAbstractSpace{\vskip16pt plus9pt minus13pt}
\newcommand\afterKeywordsSpace{\vskip16pt plus9pt minus13pt}
\newcommand\afterArxivSpace{\vskip3pt plus0.01fil minus10pt}
\newcommand\afterDedicatedSpace{\vskip0pt plus0.01fil}
\newcommand\afterTocSpace{\bigskip\medskip}
\newcommand\afterTocRuleSpace{\bigskip\bigskip}
\newlength{\affiliationsSep}
\newcommand\beforetochook{\pagestyle{myplain}\pagenumbering{roman}}

\DeclareFixedFont\trfont{OT1}{phv}{b}{sc}{11}

\renewcommand\maketitle{
\pagestyle{empty}
\thispagestyle{titlepage}
\setcounter{page}{0}
\noindent{\small\scshape\@fpheader}\@preprint\par
\afterLogoSpace
\if!\@subheader!\else\noindent{\trfont{\@subheader}}\fi
\afterSubheaderSpace
\if!\@proceeding!\else\noindent{\sc\@proceeding}\fi
\afterProceedingsSpace
{\LARGE\flushleft\sffamily\bfseries\@title\par}
\afterTitleSpace
\hrule height 1.5\p@%
\afterRuleSpace
\if!\@collaboration!\else
{\Large\bfseries\sffamily\raggedright\@collaboration}\par
\afterCollaborationSpace
\fi
\if!\@collaborationImg!\else
{\normalsize\bfseries\sffamily\raggedright\@collaborationImg}\par
\afterCollaborationImgSpace
\fi
{\bfseries\raggedright\sffamily\the\auth@toks\par}
\afterAuthorSpace
\ifaffil\begin{list}{}{%
\setlength{\leftmargin}{0.28cm}%
\setlength{\labelsep}{0pt}%
\setlength{\itemsep}{\affiliationsSep}%
\setlength{\topsep}{-\parskip}}
\itshape\small%
\the\affil@toks
\end{list}\fi
\afterAffiliationSpace
\ifemailadd 
\noindent\hspace{0.28cm}\begin{minipage}[l]{.9\textwidth}
\begin{flushleft}
\textit{E-mail:} \the\email@toks
\end{flushleft}
\end{minipage}
\else 
\PackageWarningNoLine{\jname}{E-mails are missing.\MessageBreak Plese use \protect\emailAdd\space macro to provide e-mails.}
\fi
\afterEmailSpace
\if!\@xtum!\else\noindent{\@xtum}\afterXtumSpace\fi
\if!\@abstract!\else\noindent{\renewcommand\baselinestretch{.9}\textsc{Abstract:}}\ \@abstract\afterAbstractSpace\fi
\if!\@keywords!\else\noindent{\textsc{Keywords:}} \@keywords\afterKeywordsSpace\fi
\if!\@arxivnumber!\else\noindent{\textsc{ArXiv ePrint:}} \href{https://arxiv.org/abs/\@arxivnumber}{\@arxivnumber}\afterArxivSpace\fi
\if!\@dedicated!\else\vbox{\small\it\raggedleft\@dedicated}\afterDedicatedSpace\fi
\ifnotoc\else
\iftoccontinuous\else\newpage\fi
\beforetochook\hrule
\tableofcontents
\afterTocSpace
\hrule
\afterTocRuleSpace
\fi
\setcounter{footnote}{0}
\pagestyle{myplain}\pagenumbering{arabic}
} 

\renewcommand{\baselinestretch}{1.1}\normalsize
\divide\@tempdima\baselineskip
\@tempcnta=\@tempdima
\skip\@mpfootins = \skip\footins
\usepackage[T1]{fontenc}
\usepackage{amsmath,amssymb,bm,mathtools}
\usepackage{graphicx,booktabs,array,longtable}
\usepackage{xcolor,hyperref}
\usepackage[font=small,labelfont=bf]{caption}
\usepackage{enumitem}
\usepackage{placeins}
\newif\ifmarked\markedfalse
\definecolor{revisionred}{RGB}{175,0,0}
\newcommand{\rev}[1]{{\ifmarked\color{revisionred}\fi #1}}

\numberwithin{equation}{section}
\renewcommand{\@dotsep}{10000}

\newcommand\ps@myplain{
\pagenumbering{arabic}
\renewcommand\@oddfoot{\hfill-- \thepage\ --\hfill}
\renewcommand\@oddhead{}}
\let\ps@plain=\ps@myplain

\newcommand\ps@titlepage{\renewcommand\@oddfoot{}\renewcommand\@oddhead{}}

\numberwithin{equation}{section}

\renewcommand\section{\@startsection{section}{1}{\z@}%
                                   {-3.5ex \@plus -1.3ex \@minus -.7ex}%
                                   {2.3ex \@plus.4ex \@minus .4ex}%
                                   {\normalfont\large\bfseries}}
\renewcommand\subsection{\@startsection{subsection}{2}{\z@}%
                                   {-2.3ex\@plus -1ex \@minus -.5ex}%
                                   {1.2ex \@plus .3ex \@minus .3ex}%
                                   {\normalfont\normalsize\bfseries}}
\renewcommand\subsubsection{\@startsection{subsubsection}{3}{\z@}%
                                   {-2.3ex\@plus -1ex \@minus -.5ex}%
                                   {1ex \@plus .2ex \@minus .2ex}%
                                   {\normalfont\normalsize\bfseries}}
\renewcommand\paragraph{\@startsection{paragraph}{4}{\z@}%
                                   {1.75ex \@plus1ex \@minus.2ex}%
                                   {-1em}%
                                   {\normalfont\normalsize\bfseries}}
\renewcommand\subparagraph{\@startsection{subparagraph}{5}{\z@}%
                                   {1.75ex \@plus1ex \@minus .2ex}%
                                   {-1em}%
                                   {\normalfont\normalsize\itshape}}

\def\fnum@figure{\textbf{\figurename\nobreakspace\thefigure}}
\def\fnum@table{\textbf{\tablename\nobreakspace\thetable}}

\long\def\@makecaption#1#2{%
  \vskip\abovecaptionskip
  \sbox\@tempboxa{\small #1. #2}%
  \ifdim \wd\@tempboxa >\hsize
    \small #1. #2\par
  \else
    \global \@minipagefalse
    \hb@xt@\hsize{\hfil\box\@tempboxa\hfil}%
  \fi
  \vskip\belowcaptionskip}

\renewenvironment{thebibliography}[1]{%
\begin{oldthebibliography}{#1}%
\small%
\raggedright%
\setlength{\itemsep}{5pt plus 0.2ex minus 0.05ex}%
}%
{%
\end{oldthebibliography}%
}
\makeatother

\title{\boldmath   Coherent Fronts in Krylov Chains Beyond the Conformal Regime }

\author[]{Mohammad Reza Tanhayi}

\affiliation[]{Department of Physics, CT.C, Islamic Azad University, Tehran, Iran\\ P.O. Box 14676-86831,	Tehran, Iran}
\affiliation[]{School of Quantum Physics and Matter
	Institute for Research in Fundamental Sciences (IPM),
	P.O. Box 19395-5531, Tehran, Iran}

\affiliation[]{Institute of Biosocial and Quantum Science and Technologies, CT.C, Islamic Azad University, Tehran, Iran}
\emailAdd{mtanhayi@ipm.ir}

\abstract{
\rev{\begin{abstract}
		
	We study coherent front propagation in semi-infinite Krylov chains beyond the conformal regime. In particular, we consider two types of asymptotic Lanczos coefficients: Hermite (square-root) and constant hopping. We derive an exact finite-cut representation that separates the dynamics of the shallow Krylov sector from those of the asymptotic tail. We show that the two regimes differ in how they retain information about boundary emissions. Together with the conformal regime, the Hermite regime acts as a time-resolved filter, preserving the history of emissions. In contrast, constant hopping acts as a temporal integrator, with the front profile depending only on the time-integrated boundary amplitude. We connect these regimes to physical models, including the critical Ising chain and thermal free particles.
	\end{abstract}
}
}

\begin{document}
\maketitle
\flushbottom

\section{Introduction}

The dynamics of quantum operators provides a powerful framework for investigating quantum chaos, information spreading, and the emergence of complexity in many-body systems \cite{AvdoshkinDymarsky2020,Parker2019}. A central tool in this investigation might be the Krylov construction: the repeated application of the Liouvillian to a seed operator, followed by Lanczos orthogonalization, generates an orthonormal basis for the operator subspace \cite{Nandy2025,Geometry2022, Alishahiha2025,Alishahiha2023,alishahiha2026krylovdistribution}. In this basis, the Liouvillian is mapped to a tridiagonal Jacobi operator, which makes the operator evolution equivalent to wave propagation along a semi-infinite one-dimensional chain. The nearest-neighbor hopping amplitudes, the Lanczos coefficients, govern this propagation and encode the underlying spectral measure of the seed. Through the deep correspondence between Jacobi operators, spectral measures, and orthogonal polynomials, this construction provides a systematic framework for relating spectral density to operator growth \cite{Rabinovici2026, Alishahiha2026Mpemba, MueckYang2022, CaputaDatta2021, Lanczos, ViswanathMuller1994, alishahiha2026hallsexactuncertaintyrelation}.

Operator Krylov complexity, quantified by the mean position of the evolving operator within the Krylov basis, 
provides only a coarse-grained view of the dynamics \cite{Parker2019, Rabinovici2026}. It essentially compresses the entire dynamical history into a single moment, potentially obscuring finer spatial and temporal features of the evolution. Current research has sought to link Lanczos growth to the universal operator growth hypothesis in chaotic systems, with applications spanning quantum many-body systems, conformal field theories, and holographic models \cite{Barbon2019, DymarskySmolkin2021, AvdoshkinDymarsky2024,  Rabinovici2025, JeongPedraza2026, alishahiha2026scalarspinorrealizationsconformal}. However, a critical nuance remains: asymptotically linear Lanczos coefficients are not a definitive signature of chaos alone, as they also emerge in conformal systems with specific algebraic structures \cite{DymarskySmolkin2021, AvdoshkinDymarsky2024, Fullgraf2026, Chapman2025, alishahiha2026krylovspacememorycores}. For further context on the connections between Krylov complexity and quantum information, we refer to \cite{Chowdhury2026,Zhang2025wqj, Alishahiha2026qzc, Adhikari2026, AlfinitoBeccaria2026,Alishahiha2025t,Vasli2024}.

To resolve these nuances, one must move beyond the mean Krylov depth and investigate the full spatial distribution of probability across the chain. Such an approach allows us to resolve the ``coherent fronts'' of propagation, features that are invisible to moment-based complexity measures. The spectral formulation of Krylov dynamics is ideally suited for this task. Since the Lanczos coefficients determine the recurrence relation for the associated orthogonal polynomials, while the spectral measure determines their moments and return amplitudes \cite{MueckYang2022, Chin2010, Szego1975, DLMF}, analytically tractable spectral measures offer a window into distinct propagation regimes. Building on the conformal (linear) tail analyzed in Ref.~\cite{Alishahiha2026Conformal}, in this paper we study the additional regimes-Hermite (square-root) and constant hopping- identified through the asymptotic behavior of the Lanczos coefficients (hopping profile). We show that linearly growing, square-root, and constant Lanczos coefficients correspond to fundamentally different classes of coherent fronts, and we demonstrate how each class uniquely filters the temporal information of the initial boundary emission.

In this work, we investigate these questions by studying occupation fronts along a semi-infinite Krylov chain. We divide the chain into a finite shallow sector of \(d\) sites, labeled \(n=0,\dots,d-1\), and a semi-infinite tail, labeled \(n=d,d+1,\dots\), coupled through an interface hopping \(v\) between sites \(d-1\) and \(d\). The initial state is localized at site \(0\), while the tail is initially unoccupied. The boundary amplitude is \(c_b(t)=\psi_{d-1}(t)\). Because the two sectors are dynamically coupled, \(c_b(t)\) incorporates the backreaction of the tail on the emission process; the shallow sector acts as the source, while the tail contributes to the coupled boundary dynamics. Once \(c_b(t)\) is determined self-consistently, the amplitude at a tail site can be expressed as a time convolution of the isolated-tail propagator with the boundary source \(v c_b(t)\). Consequently, the occupation depends coherently on the full history of boundary emission: contributions emitted at different times can interfere, and the resulting probability distribution cannot, in general, be reconstructed from an instantaneous emission rate. The occupation front thus provides a means of probing the temporal structure of the shallow-sector dynamics through propagation along the tail. We characterize the spatial distribution using the cumulative occupation
\begin{equation}
\mathcal{P}_R(t)=\sum_{n=0}^{R}|\psi_n(t)|^2,
\label{eq:cumulative-definition}
\end{equation}
with \(R\ge d\), where \(\psi_n(t)\) is the normalized amplitude at site \(n\) and \(\sum_{n=0}^{\infty}|\psi_n(t)|^2=1\). The quantity \(\mathcal{P}_R(t)\) measures the probability contained between the initial site and the cut at depth \(R\), while \(1-\mathcal{P}_R(t)\) gives the probability beyond the cut. The cut should be understood as a diagnostic tool for the evolving distribution, not as a physical boundary: it does not alter the Hamiltonian and does not introduce an additional boundary condition. We focus on the moving-cut regime, in which \(R=R(t)\) increases with time on the characteristic scale of the propagating front. Unlike the mean Krylov depth, the cumulative occupation at a specified cut, and its dependence on \(R\), resolves the probability distribution up to that depth, allowing us to track the front's position, shape, and sensitivity to the emission history.

We first consider and review the conformal tail, for which the Lanczos coefficients grow linearly with Krylov depth. Although this behavior plays a central role in the universal operator growth hypothesis \cite{Parker2019}, it also arises naturally in conformal systems and is therefore not, by itself, sufficient to diagnose chaos \cite{DymarskySmolkin2021,AvdoshkinDymarsky2024}. The particular conformal construction considered here, including its realization through a boundary oscillator coupled to a conformal sector with a thermal AdS\(_2\) description, was studied in Ref.~\cite{Alishahiha2026Conformal}. That work established an exact finite-cut occupation kernel and a coherent description of the moving front in terms of a filtered boundary-emission amplitude, and it further demonstrated that the front retains information about shallow-sector dynamics through the temporal structure of the boundary source. These results are reviewed here to establish a reference framework for the present comparison; the conformal coherent-front construction itself is not a new result of this work.

The finite-cut analysis is then extended to square-root and constant-hopping tails. For the square-root (Hermite) tail, the propagator admits a coherent-state representation, and the occupation of the isolated tail follows a Poisson distribution. The resulting front propagates on a quadratic time scale, with its characteristic depth proportional to the square of time. In the moving-front limit, the cumulative occupation is governed by a Gaussian filter acting on the boundary-emission amplitude. Because this filter retains temporal information about the release process, the leading front profile remains sensitive to the history of the shallow-sector dynamics.

The constant-hopping tail exhibits a qualitatively different propagation regime. Its propagator can be expressed in terms of Bessel functions, and the occupation front advances linearly in time. Near the outer edge, the front is described by an Airy turning-point limit, which captures the transition between the oscillatory propagation region and the exponentially suppressed region beyond it. In this regime, and for emission times differing by fixed \(O(1)\) shifts, the leading rescaled probability beyond the cut depends on the boundary-emission history only through the time-integrated amplitude \(\int ds\,c_b(s)\), rather than through a time-resolved filter. Emission histories with long temporal support comparable to \(t\) are not captured by this leading statement. The constant-hopping chain therefore provides a contrasting example in which asymptotic propagation suppresses temporal distinctions that remain visible in the conformal and square-root regimes.

The main contribution of this work is a unified comparison of these three propagation regimes within a coherent finite-cut framework. This comparison distinguishes two aspects of occupation-front dynamics: the scale at which probability reaches large Krylov depth and the extent to which the front preserves information about the boundary-emission history. Although both are governed by the asymptotic hopping coefficients, they respond differently to changes in the hopping law. The conformal and square-root tails retain time-resolved information through filters acting on the boundary amplitude, whereas the constant-hopping tail retains only an integrated amplitude at leading order in the Airy edge scaling. The moving occupation front thus provides a complementary probe of Krylov dynamics, revealing features of coherent propagation that are not captured by conventional complexity measures alone. Finally, we discuss physical realizations of the square-root and constant-hopping profiles, including a critical Ising chain, a free particle, and a Gaussian bosonic bath. We distinguish exact constructions based on specified spectral measures from extensions involving a coupled boundary oscillator, for which the dressed Lanczos coefficients require a separate analysis.

The remainder of the paper is organized as follows. Section~\ref{sec:conformal} reviews the conformal coherent-front construction of Ref.~\cite{Alishahiha2026Conformal}, including the tail propagator, the exact finite-cut occupation formula, and the moving-front profile. Section~\ref{sec:hermite} analyzes the square-root hopping tail, deriving its finite-cut occupation, Gaussian moving-front profile, and early-edge behavior. Section~\ref{sec:constant} treats the constant-hopping tail using the Bessel propagator and its Airy turning-point limit. Finally, Section~\ref{sec:physical} discusses physical realizations of the square-root and constant-hopping profiles, including a critical Ising chain, a free particle, and a Gaussian bosonic bath, and clarifies the distinction between exact spectral constructions and boundary-oscillator extensions.

\section{Coherent fronts in a conformal Krylov tail}
\label{sec:conformal}

This section reviews the coherent fronts in the conformal Krylov chain studied in Ref.~\cite{Alishahiha2026Conformal}. 
Our purpose is to establish the
physical setup and the main formulas that will serve as a reference for the two tails studied in the following sections. In particular,
we introduce a finite shallow sector coupled to a semi-infinite
conformal tail, explain how probability is coherently emitted into
the tail, and describe the resulting occupation front. The conformal
case is therefore used here as a framework for comparison, rather
than presented as a new result.

\subsection{The shallow sector and the conformal propagator}

Consider a chain consisting of \(d\) shallow sites,
\(j=0,\ldots,d-1\), followed by a semi-infinite tail. The shallow
sector is described by
\begin{equation}
K_{\mathrm{sh}}=
\sum_{j=1}^{d-1}u_j
\bigl(
|e_{j-1}\rangle\langle e_j|
+\mathrm{h.c.}
\bigr),
\qquad u_j>0,
\label{eq:review-shallow}
\end{equation}
and is connected to the tail through an interface hopping \(v>0\).
The full generator is
\begin{equation}
K=
\begin{pmatrix}
K_{\mathrm{sh}} & v|e_{d-1}\rangle\langle 0_T|\\
v|0_T\rangle\langle e_{d-1}| & K_T
\end{pmatrix}.
\label{eq:review-fullK}
\end{equation}
We use the full-chain amplitudes \(\psi_n(t)\), the shallow-sector
amplitudes \(c_j(t)=\langle e_j|\psi(t)\rangle\), and the tail
amplitudes \(\xi_j(t)=\langle j_T|\psi(t)\rangle\). Their relation is
\begin{equation}
\psi_n(t)=
\begin{cases}
c_n(t), & 0\leq n\leq d-1,\\
\xi_{n-d}(t), & n\geq d.
\end{cases}
\label{eq:review-amplitude-map}
\end{equation}
Here \(|0_T\rangle\) is the first site of the tail and the tail generator appearing in Eq.~\eqref{eq:review-fullK} is
\begin{equation}
K_T=\sum_{j=1}^{\infty}b_j
\bigl(|(j-1)_T\rangle\langle j_T|+\mathrm{h.c.}\bigr),
\label{eq:review-KT}
\end{equation}
where tail hopping coefficients are
\begin{equation}
b_j=\alpha\sqrt{j(j+2k-1)},
\qquad j\geq1,\qquad \alpha>0,\quad k>0.
\label{eq:review-tail-bonds}
\end{equation}
Noting that at large depth, these coefficients grow linearly,
\(b_j\sim\alpha j\), where, this is the defining feature of the conformal
tail considered here.

We start with the state localized at the first shallow site,
\(|\psi(0)\rangle=|e_0\rangle\), while the tail is empty. Let
\[
c_b(t)\equiv c_{d-1}(t)
\]
denote the amplitude at the last shallow site, which is also the
site coupled directly to the tail. Importantly, \(c_b(t)\) is the
amplitude in the full coupled system: it includes the effect of amplitude that has entered the tail and
subsequently returned to the shallow sector.

For this conformal tail, the boundary return amplitude and the
propagator from the first tail site to site \(j\) are known exactly:
\begin{equation}
C_k(t)=
\langle 0_T|e^{-\ii K_Tt}|0_T\rangle
=\text{sech}^{2k}(\alpha t),
\qquad
\langle j_T|e^{-\ii K_Tt}|0_T\rangle
=(-\ii)^j f_j(t),
\label{eq:review-tail-propagator}
\end{equation}
where
\begin{equation}
f_j(t)=
\sqrt{\frac{(2k)_j}{j!}}\,
\tanh^j(\alpha t)\text{sech}^{2k}(\alpha t).
\label{eq:review-fj}
\end{equation}
The amplitude at tail site \(j\) follows by solving the tail
equation with the boundary source \(v c_b(t)\):
\begin{equation}
\xi_j(t)=
-\ii v(-\ii)^j
\int_0^t f_j(t-s)c_b(s)\,\dd s .
\label{eq:review-emission}
\end{equation}
This expression has a simple interpretation. The tail can receive
amplitude from the shallow sector at every earlier time \(s\).
These contributions must be added as amplitudes, including their
phases, before taking the absolute square. Emission at different
times can therefore interfere. This coherent time dependence is
the reason that the occupation formulas below involve two time
integrals.

\subsection{Occupation below a finite cut}

We measure how much probability lies within a finite part of the
chain. Let \(N\) be the number of tail sites included in the
observation region. The last included site is then
\(R=d+N-1\), and the cumulative occupation is
\begin{equation}
\cP_{d+N-1}(t)=
\sum_{n=0}^{d+N-1}|\psi_n(t)|^2.
\label{eq:review-cumulative}
\end{equation}
Since the full evolution conserves probability, the probability
outside this region is \(1-\cP_{d+N-1}(t)\). Using the emission
amplitude in Eq.~\eqref{eq:review-emission}, we obtain
\begin{align}
\cP_{d+N-1}(t)
=1-v^2\int_0^t\dd s\int_0^t\dd s'\,
&c_b(s)c_b(s')^*C_k(s-s')
\nonumber\\[-2pt]
{}\times&
I_{Q_t(s,s')}(N,2k),
\label{eq:review-finite-cut}
\end{align}
where the regularized incomplete beta function is defined by
\begin{equation}
I_z(a,b)=\frac{B_z(a,b)}{B(a,b)},\qquad
B_z(a,b)=\int_0^z x^{a-1}(1-x)^{b-1}\,\dd x,
\quad B(a,b)=B_1(a,b),
\label{eq:review-incomplete-beta}
\end{equation}
and
\begin{equation}
Q_t(s,s')=
\tanh[\alpha(t-s)]\tanh[\alpha(t-s')].
\label{eq:review-Q}
\end{equation}
The two time variables \(s\) and \(s'\) describe two emission
events. The factor \(c_b(s)c_b(s')^*\) keeps track of their relative
phase, while \(C_k(s-s')\) describes propagation within the tail.
The incomplete beta function accounts for the sum over all tail
sites beyond the observation cut. Together, these factors give the
exact probability outside the cut.

Although individual terms in the double integral can have either
sign, the complete quadratic form is nonnegative. This follows
because the kernel is built from products of propagation amplitudes.
Thus the finite-cut occupation is determined by the full coherent
emission history, not just by the instantaneous value of the
boundary amplitude.

\subsection{The moving front and the incomplete-gamma filter}

To follow the spreading probability at large times, we let the
observation cut move outward as time increases. For the conformal
tail, the appropriate scaling variable is
\begin{equation}
y=4N e^{-2\alpha t},
\qquad
t_N(y)=\frac{1}{2\alpha}\log\frac{4N}{y}.
\label{eq:review-moving-coordinate}
\end{equation}
We take \(N,t\to\infty\) while keeping \(y>0\) fixed, this choice
moves the observation cut along the occupation front, so that the
large-\(N\) limit gives a nontrivial profile. Note that \(y\) decreases
as time increases at fixed \(N\); within the scaling profile, larger
\(y\) corresponds to a cut farther ahead of the front.

Assume that the coupled system has complete escape into the tail,
with no trapped component, and that the boundary history is sufficiently
integrable to justify extending the time integrals to \(\infty\) and
interchanging the scaling limit with those integrals. Under these
conditions, the cumulative occupation approaches
\begin{align}
\cP_{d+N-1}\bigl(t_N(y)\bigr)
&\longrightarrow \mathcal F_k(y),
\nonumber\\
\mathcal F_k(y)
&=
1-v^2\int_0^\infty\dd s
\int_0^\infty\dd s'\,
c_b(s)c_b(s')^*C_k(s-s')
\mathcal Q\!\left(2k,yA(s,s')\right),
\label{eq:review-front}
\end{align}
where
\begin{equation}
A(s,s')=
\frac{e^{2\alpha s}+e^{2\alpha s'}}{2},
\qquad
\mathcal Q(a,x)=\frac{\Gamma(a,x)}{\Gamma(a)}.
\label{eq:review-AQ}
\end{equation}
Here \(\Gamma(a,x)=\int_x^\infty z^{a-1}e^{-z}\,\dd z\), and
\(\mathcal Q(a,x)=\Gamma(a,x)/\Gamma(a)\) is the regularized upper
incomplete gamma function. The limiting profile satisfies
\[
\mathcal F_k(0^+)=0,
\qquad
\mathcal F_k(\infty)=1.
\]
Thus, as \(y\) increases, the observation cut lies farther ahead
of the front and captures a larger fraction of the total
probability.

The profile has a useful simpler form after differentiation. Define
the filtered boundary amplitude
\begin{equation}
\mathcal H_k(y)=
\int_0^\infty e^{2k\alpha s}c_b(s)
\exp\!\left[-\frac{y}{2}e^{2\alpha s}\right]\dd s .
\label{eq:review-filter}
\end{equation}
Then the derivative of the front profile factorizes:
\begin{equation}
\mathcal F_k'(y)=
\frac{v^2y^{2k-1}}{\Gamma(2k)}
|\mathcal H_k(y)|^2 .
\label{eq:review-filtered-front}
\end{equation}
This result separates the roles of the two parts of the system.
The conformal tail determines the form of the filter, while the
shallow sector determines the boundary history \(c_b(s)\) that
passes through it. Because the filter acts on the amplitude before
its absolute square is taken, it retains interference between
emission events at different times.

We can also use this formula to understand the large-\(y\) edge of the
scaling profile, corresponding to \(y\to\infty\). At very short times, the
initial state must propagate through all \(d-1\) shallow-sector
hoppings before it reaches the interface. Define their product by
\begin{equation}
U=\prod_{j=1}^{d-1}u_j,
\qquad U=1\quad\text{for }d=1.
\label{eq:review-U}
\end{equation}
The resulting short-time boundary amplitude is
\begin{equation}
c_b(s)=
\frac{(-\ii)^{d-1}U}{(d-1)!}\,
s^{d-1}+O(s^{d+1}).
\label{eq:review-early-amplitude}
\end{equation}
For large \(y\), the exponential in Eq.~\eqref{eq:review-filter}
strongly suppresses contributions from later times. This large-\(y\) edge
therefore probes only the short-time behavior of \(c_b(s)\).
Substituting Eq.~\eqref{eq:review-early-amplitude} into the
filtered-front expression gives
\begin{equation}
1-\mathcal F_k(y)\sim
\frac{v^2U^2}{\Gamma(2k)\alpha^{2d}}\,
y^{\,2k-1-2d}e^{-y},
\qquad y\to\infty.
\label{eq:review-early-edge}
\end{equation}
The exponential decay in this expression is set by propagation
through the conformal tail. The power of \(y\) and its coefficient,
on the other hand, depend on the number and strengths of the
hoppings in the shallow sector. In this way, the large-\(y\) edge connects
the large-depth front to the short-time dynamics near the initial
site.

\section{Gaussian-filtered occupation fronts in the Hermite tail}
\label{sec:hermite}

We now consider the Hermite tail, whose hopping coefficients grow
as the square root of the site number. In contrast to the conformal
tail discussed in Sec.~\ref{sec:conformal}, propagation from the
boundary site produces a Poisson distribution of site occupations.
Its mean grows quadratically in time, so the associated front moves
as \(N\sim\alpha^2t^2\).

We retain the shallow-sector setup and finite-cut occupation
introduced in Sec.~\ref{sec:conformal}. The change in the tail
propagator leads, in the moving-front limit, to a Gaussian filter
acting on the boundary-emission history. We derive the resulting
scaling profile and its early-edge asymptotics.

\subsection{The Hermite propagator and coherent emission}

Consider a semi-infinite tail with sites \(j=0,1,2,\ldots\) and
hopping coefficients
\begin{equation}
b_j^{\mathrm H}=\alpha\sqrt j,
\qquad j\geq1,\qquad \alpha>0.
\label{eq:hermite-bonds}
\end{equation}
The boundary spectral density associated with this Jacobi chain is Gaussian:
\begin{equation}
\rho_G(\omega)=
\frac{1}{\sqrt{2\pi}\alpha}
\exp\!\left(-\frac{\omega^2}{2\alpha^2}\right),
\label{eq:hermite-density}
\end{equation}
its Fourier transform gives the boundary return amplitude,
\begin{align}
C_G(t)
&=
\langle 0_T|e^{-\ii K_Tt}|0_T\rangle
\nonumber\\
&=
\int_{-\infty}^{\infty}
e^{-\ii\omega t}\rho_G(\omega)\,\dd\omega
=
e^{-\alpha^2t^2/2}.
\label{eq:hermite-return}
\end{align}
The propagator from the boundary site to site \(j\) is
\begin{equation}
\langle j_T|e^{-\ii K_Tt}|0_T\rangle
=(-\ii)^j f_j(t),
\qquad
f_j(t)=
e^{-\alpha^2t^2/2}
\frac{(\alpha t)^j}{\sqrt{j!}},
\label{eq:hermite-amplitudes}
\end{equation}
and the corresponding site occupation is
\begin{equation}
|f_j(t)|^2=
e^{-\alpha^2t^2}
\frac{(\alpha^2t^2)^j}{j!},
\label{eq:hermite-probabilities}
\end{equation}
where this is a Poisson distribution with mean and variance
\begin{equation}
\lambda(t)=\alpha^2t^2,
\label{eq:hermite-poisson-mean}
\end{equation}
and the wave packet is centered at a depth
\begin{equation}
N_{\mathrm{front}}(t)\simeq\alpha^2t^2,
\label{eq:hermite-front-position}
\end{equation}
with a width of order \(\alpha t\) in site number. We couple this tail to the finite shallow sector of
Sec.~\ref{sec:conformal}, with internal hoppings
\(u_1,\ldots,u_{d-1}\) and interface coupling \(v\). The initial
state is localized at the first shallow site, and the tail is
initially empty. As before, \(c_b(t)\equiv c_{d-1}(t)\) denotes the
amplitude at the last shallow site in the full coupled system; it
includes the backreaction of the tail and is not an externally
prescribed source. The full-chain amplitudes \(\psi_n(t)\),
shallow-sector amplitudes \(c_j(t)\), and tail amplitudes
\(\xi_j(t)\) are related by \eqref{eq:review-amplitude-map}. By
contrast, \(C_G(t)\) denotes the return amplitude of the isolated
Hermite tail, not a site amplitude of the coupled system.\\
The tail amplitudes follow from the Duhamel formula:
\begin{equation}
\xi_j(t)=
-\ii v(-\ii)^j
\int_0^t f_j(t-s)c_b(s)\,\dd s .
\label{eq:hermite-emission}
\end{equation}
As in the conformal case, the amplitude at each tail site is a
coherent sum over all earlier emission times. The contributions
from different times must therefore be combined with their
relative phases before the probability is calculated.

\subsection{Exact finite-cut occupation}

Let \(N\geq1\) be the number of tail sites included in the
observation region, namely the sites \(0,\ldots,N-1\). The
observation cut then lies at \(R=d+N-1\), and the cumulative
occupation is
\begin{equation}
\cP_{d+N-1}(t)=
\sum_{n=0}^{d+N-1}|\psi_n(t)|^2.
\label{eq:hermite-retained}
\end{equation}
Assuming the full state is normalized, the occupation beyond the cut is
\(1-\cP_{d+N-1}(t)\). Substituting the emission amplitude
\eqref{eq:hermite-emission}, we obtain
\begin{align}
1-\cP_{d+N-1}(t)
&=
v^2\int_0^t\dd s\int_0^t\dd s'\,
c_b(s)c_b(s')^*
\mathcal K_N(t;s,s'),
\label{eq:hermite-exact-outside}\\
\mathcal K_N(t;s,s')
&=
\sum_{j=N}^{\infty}f_j(t-s)f_j(t-s').
\label{eq:hermite-KN}
\end{align}
The kernel is positive semidefinite as a two-time kernel, because
it is a Gram kernel formed by summing products of propagation
amplitudes over the sites beyond the cut. It need not be interpreted
as a probability density pointwise in \((s,s')\); nonnegativity
applies to the complete quadratic form.

For the Hermite propagator, this sum can be written explicitly:
\begin{align}
\mathcal K_N(t;s,s')
&=
e^{-\frac{\alpha^2}{2}[(t-s)^2+(t-s')^2]}
\sum_{j=N}^{\infty}
\frac{[\alpha^2(t-s)(t-s')]^j}{j!}.
\label{eq:hermite-kernel-sum}
\end{align}
For real \(\lambda\geq0\), define the Poisson upper-tail function
\begin{equation}
\mathsf P_N(\lambda)=
e^{-\lambda}\sum_{j=N}^{\infty}\frac{\lambda^j}{j!}.
\label{eq:hermite-poisson-tail}
\end{equation}
The identity
\begin{align}
&-\frac{\alpha^2}{2}
\left[(t-s)^2+(t-s')^2\right]
+\alpha^2(t-s)(t-s')
\nonumber\\
&\hspace{35mm}
=-\frac{\alpha^2}{2}(s-s')^2
\end{align}
then gives
\begin{equation}
\mathcal K_N(t;s,s')=
C_G(s-s')\,
\mathsf P_N\!\left(
\alpha^2(t-s)(t-s')
\right).
\label{eq:hermite-kernel-exact}
\end{equation}
Consequently, the exact finite-cut occupation is
\begin{align}
\cP_{d+N-1}(t)
=1-v^2\int_0^t\dd s\int_0^t\dd s'\,
&c_b(s)c_b(s')^*C_G(s-s')
\nonumber\\[-2pt]
{}\times&
\mathsf P_N\!\left(
\alpha^2(t-s)(t-s')
\right).
\label{eq:hermite-exact-P}
\end{align}
This formula has a useful interpretation. The return amplitude
\(C_G(s-s')\) describes the temporal coherence between two
emission events, while the Poisson upper tail gives the part of
their propagated wave packet lying beyond the observation cut.
The two-time integral combines these contributions and retains
the interference between emissions at different times.

\subsection{The moving front and the Gaussian filter}

Since the mean depth of the isolated-tail wave packet is
\(\alpha^2t^2\), the front reaches site \(N\) at a time of order
\(\sqrt N/\alpha\). We therefore introduce the moving coordinate
\begin{equation}
u=t-\frac{\sqrt N}{\alpha},
\qquad
t_N(u)=\frac{\sqrt N}{\alpha}+u,
\label{eq:hermite-moving-coordinate}
\end{equation}
and take \(N\to\infty\) with \(u\) fixed. Thus the cut depth and
time are sent to infinity together, while their difference from the
ballistic-in-\(\sqrt N\) front remains finite. Unlike the conformal
coordinate \(y\), the coordinate \(u\) increases with time at fixed
cut depth.

For fixed emission times \(s,s'\), the Poisson parameter in
Eq.~\eqref{eq:hermite-kernel-exact} becomes
\begin{align}
\lambda_N(u;s,s')
&=
\alpha^2[t_N(u)-s][t_N(u)-s']
\nonumber\\
&=
N+\alpha\sqrt N(2u-s-s')
+\alpha^2(u-s)(u-s'),
\label{eq:hermite-lambda-scaling}
\end{align}
in particular, one can verify that
\begin{equation}
\frac{\lambda_N(u;s,s')-N}{\sqrt N}
\longrightarrow
\alpha(2u-s-s').
\end{equation}
The central-limit theorem for the Poisson distribution then gives
\begin{equation}
\mathsf P_N(\lambda_N)
\longrightarrow
\Phi\!\left(\alpha(2u-s-s')\right),
\label{eq:hermite-poisson-limit}
\end{equation}
where
\begin{equation}
\Phi(x)=
\frac{1}{\sqrt{2\pi}}
\int_{-\infty}^{x}e^{-z^2/2}\,\dd z
\label{eq:hermite-normal-cdf}
\end{equation}
is the standard normal cumulative distribution function.

We assume that the coupled system escapes completely into the tail, with no non-decaying trapped component, and that the boundary history decays sufficiently rapidly to justify extending the time integrals to \([0,\infty)\) and interchanging the scaling limit with integration. 
The cumulative occupation then has the scaling limit
\begin{align}
\cP_{d+N-1}\bigl(t_N(u)\bigr)
&\longrightarrow \mathcal F_G(u),
\nonumber\\
\mathcal F_G(u)
&=
1-v^2\int_0^\infty\dd s\int_0^\infty\dd s'\,
c_b(s)c_b(s')^*C_G(s-s')
\Phi\!\left(\alpha(2u-s-s')\right).
\label{eq:hermite-front}
\end{align}
The function \(\mathcal F_G(u)\) is the retained occupation in the
moving-front limit. It describes the crossover as the cut passes
through the front.

A central feature of this profile becomes apparent when we
differentiate it. The derivative of the normal cumulative
distribution is
\begin{equation}
\frac{\partial}{\partial u}
\Phi\!\left(\alpha(2u-s-s')\right)
=
\alpha\sqrt{\frac{2}{\pi}}\,
\exp\!\left[
-\frac{\alpha^2}{2}(2u-s-s')^2
\right].
\label{eq:hermite-cdf-derivative}
\end{equation}
The Gaussian in this expression combines with the return
amplitude according to
\begin{align}
&C_G(s-s')
\exp\!\left[
-\frac{\alpha^2}{2}(2u-s-s')^2
\right]
\nonumber\\
&\hspace{15mm}
=
\exp[-\alpha^2(s-u)^2]\,
\exp[-\alpha^2(s'-u)^2].
\label{eq:hermite-factorization}
\end{align}
The resulting two-time kernel factorizes into a product of two
identical Gaussian factors. Differentiation under the integral is
justified when the boundary history has the decay assumed above. We obtain
\begin{equation}
-\mathcal F_G'(u)=
v^2\alpha\sqrt{\frac{2}{\pi}}
\left|
\int_0^\infty c_b(s)e^{-\alpha^2(s-u)^2}\,\dd s
\right|^2 .
\label{eq:hermite-front-derivative}
\end{equation}
This is the central result for the Hermite tail. The derivative
of the retained occupation is the negative of the squared modulus
of a Gaussian-filtered boundary amplitude. The Gaussian has a temporal width of order \(1/\alpha\), so the
front probes the boundary history over a finite time window. Since the filtering
takes place at the amplitude level, emissions at different times
can interfere before the absolute square is taken.

Under the same complete-escape assumption, the limiting profile
satisfies
\begin{equation}
\mathcal F_G(-\infty)=1,
\qquad
\mathcal F_G(+\infty)=0,
\label{eq:hermite-front-boundaries}
\end{equation}
where, integrating the derivative gives
\begin{equation}
\int_{-\infty}^{\infty}
v^2\alpha\sqrt{\frac{2}{\pi}}
\left|
\int_0^\infty c_b(s)e^{-\alpha^2(s-u)^2}\,\dd s
\right|^2
\dd u=1.
\label{eq:hermite-front-normalization}
\end{equation}
Thus the negative derivative of the retained occupation is a
positive, normalized profile describing how probability passes
through the moving cut.

\subsection{The early edge}

We now examine the early edge of the scaling profile, corresponding
to \(u\to-\infty\). In this limit the Gaussian filter is centered
before the initial time, and its integral is dominated by emission
times close to \(s=0\). This makes the dependence on the shallow
sector particularly transparent.

As in the conformal case, the shortest path from the initial site
to the interface contains \(d-1\) shallow-sector hops. Define
\begin{equation}
U=\prod_{j=1}^{d-1}u_j,
\qquad U=1\quad\text{for }d=1,
\label{eq:hermite-U}
\end{equation}
where the short-time boundary amplitude is
\begin{equation}
c_b(s)=
\frac{(-\ii)^{d-1}U}{(d-1)!}\,
s^{d-1}+O(s^{d+1}).
\label{eq:hermite-boundary-early}
\end{equation}
The interface coupling \(v\) does not enter this leading
coefficient: reaching the last shallow site requires only the
\(d-1\) internal shallow-sector hops. The next correction is of
order \(s^{d+1}\) because the nearest-neighbour chain is bipartite.

The Gaussian filter appearing in
Eq.~\eqref{eq:hermite-front-derivative} is
\begin{equation}
\mathcal A_G(u)=
\int_0^\infty c_b(s)e^{-\alpha^2(s-u)^2}\,\dd s,
\label{eq:hermite-filter-integral}
\end{equation}
For \(u<0\), write \(L=|u|\), then one obtains
\begin{equation}
e^{-\alpha^2(s-u)^2}
=
e^{-\alpha^2u^2}
e^{-2\alpha^2Ls-\alpha^2s^2}.
\label{eq:hermite-early-gaussian}
\end{equation}
As \(L\to\infty\), the integral is dominated by times close to
\(s=0\), on the scale \(s=O((\alpha^2L)^{-1})\). We can therefore
insert the short-time expansion of \(c_b(s)\). Using
\begin{equation}
\int_0^\infty s^{d-1}e^{-2\alpha^2Ls}\,\dd s
=
\frac{(d-1)!}{(2\alpha^2L)^d},
\end{equation}
we find
\begin{equation}
\mathcal A_G(u)\sim
\frac{(-\ii)^{d-1}U}
{(2\alpha^2|u|)^d}
e^{-\alpha^2u^2},
\qquad u\to-\infty.
\label{eq:hermite-filter-early}
\end{equation}
Substitution into the derivative formula gives
\begin{equation}
-\mathcal F_G'(u)\sim
v^2\alpha\sqrt{\frac{2}{\pi}}\,
\frac{U^2}
{2^{2d}\alpha^{4d}|u|^{2d}}
e^{-2\alpha^2u^2}.
\label{eq:hermite-early-derivative}
\end{equation}

To obtain the early-edge behavior of the retained profile, we
integrate from \(-\infty\) to \(u\). The required Gaussian
asymptotic is
\begin{equation}
\int_{|u|}^{\infty}
x^{-2d}e^{-2\alpha^2x^2}\,\dd x
\sim
\frac{1}{4\alpha^2}
|u|^{-(2d+1)}e^{-2\alpha^2u^2},
\end{equation}
therefore one  obtains
\begin{equation}
1-\mathcal F_G(u)\sim
v^2\sqrt{\frac{2}{\pi}}\,
\frac{U^2}
{2^{2d+2}\alpha^{4d+1}}\,
|u|^{-(2d+1)}
e^{-2\alpha^2u^2},
\qquad u\to-\infty.
\label{eq:hermite-early-edge}
\end{equation}

The Gaussian exponential in this result is fixed by the Hermite-tail
filter. The algebraic power and its coefficient retain information
about the shallow sector through its length \(d\) and the product
\(U\) of its internal hoppings. The early edge therefore links the
large-depth front to the short-time dynamics near the initial site.

In summary, the Hermite tail produces a coherent occupation front
that advances as \(N\sim\alpha^2t^2\). Its derivative is the
negative squared modulus of a Gaussian-filtered boundary
amplitude, and its early edge has a Gaussian rather than an
exponential decay. This provides a useful contrast with the
conformal front of Sec.~\ref{sec:conformal}, while preserving the
same underlying mechanism of coherent emission from the shallow
sector into the tail.

\section{The constant-hopping tail and its Airy front}
\label{sec:constant}

We now turn to a semi-infinite chain with constant hopping
coefficients. The occupation front propagates ballistically, and its
outer edge is governed by the turning-point asymptotics of Bessel
functions. This case contrasts with the conformal and Hermite tails:
in those cases, the moving-cut limit retains the time dependence of
the boundary emission and yields a filtered occupation profile. For
constant hopping, by contrast, the leading Airy kernel becomes
independent of fixed emission-time shifts. Consequently, the leading
occupation beyond the moving cut depends on the boundary history only
through its time-integrated amplitude.

For a uniform tail, the fastest modes propagate at speed $2\alpha$,
and the temporal width of the turning-point region at depth $N$ is of
order $N^{1/3}/\alpha$. A fixed emission delay is negligible on this
scale. The unscaled probability beyond a cut in this region vanishes as
$N^{-1/3}$; we derive its leading rescaled profile and show that its
coefficient is the squared modulus of the time-integrated boundary
amplitude multiplied by a universal Airy-function integral.

\subsection{The half-line propagator and exact finite-cut occupation}

Consider a semi-infinite tail with
\begin{equation}
b_j^T=\alpha,\qquad j\geq 1,\qquad \alpha>0 .
\label{eq:constant-bonds}
\end{equation}
The modes of the isolated tail are
$\langle j_T|q\rangle=\sqrt{2/\pi}\sin[(j+1)q]$, $0<q<\pi$,
with energy $\omega(q)=2\alpha\cos q$. At the endpoint their weight is
$(2/\pi)\sin^2 q\,\dd q$. Changing variables to energy gives the
semicircular density
\begin{equation}
\rho_T(\omega)=\frac{\sqrt{4\alpha^2-\omega^2}}{2\pi\alpha^2},
\quad |\omega|<2\alpha,\qquad
\rho_T(\omega)=0\quad\text{for }|\omega|\geq 2\alpha .
\label{eq:constant-density}
\end{equation}
In the sine-mode integral for the propagator,
$2\sin q\sin[(j+1)q]=\cos(jq)-\cos[(j+2)q]$. The two cosine transforms
give the half-line propagator~\cite{MueckYang2022}
\begin{align}
\langle j_T|\ee^{-\ii K_Tt}|0_T\rangle
&=(-\ii)^j h_j(2\alpha t),\qquad
h_j(z)=J_j(z)+J_{j+2}(z)=\frac{2(j+1)}{z}J_{j+1}(z),
\label{eq:constant-propagator}\\
C_\alpha(t)&=h_0(2\alpha t)=\frac{J_1(2\alpha t)}{\alpha t}.
\label{eq:constant-return}
\end{align}
The functions are defined by continuity at $t=0$. In particular,
$C_\alpha(t)=1-\alpha^2t^2/2+O(t^4)$, as required by the single
bond incident on the endpoint.

With the same finite shallow sector and interface coupling $v$ as in
Sec.~\ref{sec:conformal}, its boundary amplitude $c_b$ generates
\begin{equation}
\xi_j(t)=-\ii v(-\ii)^j\int_0^t
h_j\bigl(2\alpha(t-s)\bigr)c_b(s)\,\dd s ,
\label{eq:constant-emission}
\end{equation}
the first omitted tail site is $j=N$. Summing
$1-\cP_{d+N-1}(t)=\sum_{j=N}^\infty|\xi_j(t)|^2$ gives the exact kernel as follows
\begin{align}
1-\cP_{d+N-1}(t)
&=v^2\int_0^t\dd s\int_0^t\dd s'\,
c_b(s)c_b(s')^*\mathcal K_N(t;s,s'),
\label{eq:constant-exact-kernel}\\
\mathcal K_N(t;s,s')
&=\sum_{j=N}^\infty
h_j\bigl(2\alpha(t-s)\bigr)h_j\bigl(2\alpha(t-s')\bigr).
\label{eq:constant-bessel-kernel}
\end{align}

\subsection{The Airy profile across the outer edge}

Cumulative occupation profiles in translation-invariant quantum walks
exhibit Airy scaling at the maximal-velocity front, where the front
region spreads subdiffusively and develops a local Airy
profile~\cite{Bhandari2019}. This behavior is the wave-packet analogue
of the Airy turning-point regime that controls the outer edge of the
constant-hopping Krylov tail considered here: in both settings a
ballistic causal front is dressed by a sub-diffusive boundary layer
whose universal shape is governed by the Airy function. For release
from a half-line endpoint, we choose the observation time and the
summation variable according to
\begin{equation}
t_N^{\mathrm A}(w)=\frac{N+wN^{1/3}}{2\alpha},\qquad
q_j=\frac{j-N}{N^{1/3}} .
\label{eq:constant-moving-cut}
\end{equation}
Positive \(w\) corresponds to an observation after the nominal arrival
time. For each fixed emission time \(s\), the Bessel argument is
\(N+wN^{1/3}-2\alpha s\). The large-order turning-point formula
\cite{DLMF} is
\begin{equation}
n^{1/3}J_n(n+z n^{1/3})
=2^{1/3}\Ai(-2^{1/3}z)+o(1),
\label{eq:constant-airy-asymptotic}
\end{equation}
uniformly for \(z\) in compact real intervals. For \(q_j\to q\), the two
Bessel terms in \(h_j\) have the same leading limit. Their sum satisfies
\begin{equation}
N^{1/3}h_j\bigl(2\alpha(t_N^{\mathrm A}(w)-s)\bigr)
\ \longrightarrow\ 2\,2^{1/3}\Ai\bigl(2^{1/3}(q-w)\bigr).
\label{eq:constant-airy-scaled}
\end{equation}
Thus, as in the quantum-walk front, the outer edge is controlled by a
universal Airy kernel; however, in the constant-hopping Krylov tail the
fixed emission time \(s\) drops out at leading order after rescaling,
so the leading occupation beyond the moving cut depends on the
boundary history only through its time-integrated amplitude.

We give a bound to control both the infinite sum over sites and the
integration over emission times. For each fixed $W>0$, all sufficiently
large $N$, $j\geq N$, and $0\leq x\leq N+W N^{1/3}$,
\begin{equation}
|J_j(x)|\leq C_W N^{-1/3}\exp[-(j-N)N^{-1/3}].
\label{eq:constant-kernel-bound}
\end{equation}
Indeed, shift the angular contour in the integral for $J_j(x)$ by
$\ii h$ with $h=N^{-1/3}$. The modulus of the integrand is
$\exp[-jh+x\sinh h\cos\theta]$. Its integral is bounded by
$C\exp[-jh+x\sinh h](1+x\sinh h)^{-1/2}$, using
$1-\cos\theta\geq 2\theta^2/\pi^2$ for $|\theta|\leq\pi$.
For $x\geq N/2$ the last factor is $O(N^{-1/3})$ and
$x\sinh h-Nh$ is bounded above. For $x<N/2$ the exponent provides
an additional factor $\exp[-cN^{2/3}]$. This proves
Eq.~\eqref{eq:constant-kernel-bound}, which applies also to the
second term $J_{j+2}$ in $h_j$.

The mesh of $q_j$ has spacing $N^{-1/3}$. Equations
\eqref{eq:constant-airy-scaled} and \eqref{eq:constant-kernel-bound}
give, by a Riemann sum with an exponentially bounded tail,
\begin{align}
N^{1/3}\mathcal K_N(t_N^{\mathrm A}(w);s,s')
&\longrightarrow \mathcal A(w),\nonumber\\
\mathcal A(w)
&=4\,2^{1/3}\int_{-2^{1/3}w}^\infty\Ai(x)^2\,\dd x .
\label{eq:constant-kernel-leading}
\end{align}
The same bound makes the rescaled kernel uniformly bounded for
$|w|\leq W$ and $0\leq s,s'\leq t_N^{\mathrm A}(w)$. If
$c_b\in L^1(0,\infty)$, dominated convergence then yields the
following leading-order result; in particular, the unscaled outside
probability vanishes as $N^{-1/3}$:
\begin{equation}
\lim_{N\to\infty}N^{1/3}
\left[1-\cP_{d+N-1}\bigl(t_N^{\mathrm A}(w)\bigr)\right]
=\mathcal A(w)\,v^2
\left|\int_0^\infty c_b(s)\,\dd s\right|^2 .
\label{eq:constant-leading-occupation}
\end{equation}
All fixed emission times contribute to the same leading Airy profile.
The entire dependence on the shallow sector is in the coefficient.

The fixed time offset $t=N/(2\alpha)+u$ corresponds to
$w=2\alpha u/N^{1/3}\to0$. The same limit argument applies along
this sequence. From the Airy equation,
$[x\Ai(x)^2-\Ai'(x)^2]'=\Ai(x)^2$, so
\begin{equation}
\mathcal A(0)=4\kappa_{\Ai},\qquad
\kappa_{\Ai}=2^{1/3}\Ai'(0)^2.
\label{eq:constant-airy-constant}
\end{equation}
Consequently the fixed-offset observable measures the value at the
center of the turning-point scale,
\begin{equation}
\lim_{N\to\infty}N^{1/3}
\left[1-\cP_{d+N-1}\bigl(N/(2\alpha)+u\bigr)\right]
=4\kappa_{\Ai}\,v^2\left|\int_0^\infty c_b(s)\,\dd s\right|^2 .
\label{eq:constant-rescaled-limit}
\end{equation}

\section{Physical realizations of constant and square-root hopping tails}
\label{sec:physical}

The constant and square-root hopping profiles studied above arise
naturally in simple physical systems. In this section, we give two
realizations and explain how their spectral measures determine the
corresponding Krylov chains. The first is a critical transverse-field
Ising chain, whose Jordan--Wigner representation gives a uniform
Majorana chain and hence constant Lanczos coefficients. The second
is a free particle in thermal equilibrium. Its transition-energy
distribution is Gaussian and produces the square-root coefficients
of the Hermite chain. We also describe a linear bosonic bath whose
spectral measure can be chosen to be the same Gaussian.

We distinguish throughout between results for an isolated bath and
results for a bath coupled to a boundary oscillator. For the isolated
Majorana and free-particle examples, the spectral measures and
Lanczos coefficients follow directly from the microscopic models.
For a coupled oscillator, however, the relevant spectral measure is
that of the combined system. Its Lanczos coefficients must therefore
be computed separately. We describe these oscillator extensions as
natural constructions to investigate, rather than as results
established here.

\subsection{Critical Ising chain and the constant-hopping tail}

Consider a semi-infinite Majorana chain with operators satisfying
\begin{equation}
\{\gamma_i,\gamma_j\}=2\delta_{ij},
\end{equation}
and the Hamiltonian and initial operator to be 
\begin{equation}
H_M=
\frac{\ii}{2}\sum_{j\geq0}t_j\gamma_j\gamma_{j+1},
\qquad
O_0=\gamma_0.
\label{eq:physical-majorana-H}
\end{equation}
The commutator with the boundary Majorana is then given by
\begin{equation}
[H_M,\gamma_0]=-\ii t_0\gamma_1.
\label{eq:physical-majorana-commutator}
\end{equation}
Thus, for the Hermitian Liouvillian
\(\mathcal L=\ii[H_M,\,\cdot\,]\), one has
\(\mathcal L\gamma_0=t_0\gamma_1\). More generally,
\begin{equation}
\mathcal L\gamma_j
=
t_j\gamma_{j+1}-t_{j-1}\gamma_{j-1},
\qquad j\geq 1.
\label{eq:physical-majorana-liouvillian}
\end{equation}
The Liouvillian therefore acts within the space spanned by the
single-Majorana operators. At infinite temperature, these operators
are orthonormal under the normalized trace inner product,
\begin{equation}
(\gamma_i|\gamma_j)
=
2^{-L}\operatorname{Tr}(\gamma_i\gamma_j)
=
\delta_{ij},
\label{eq:physical-majorana-inner-product}
\end{equation}
where \(L\) is the number of Majorana operators in a finite chain
before taking the semi-infinite limit.

It follows that the Krylov basis generated from \(O_0=\gamma_0\)
coincides with the Majorana basis, up to phase choices. The signs in
Eq.~\eqref{eq:physical-majorana-liouvillian} can be removed by
rephasing alternate basis vectors, so the Lanczos coefficients are
\begin{equation}
b_n=t_{n-1},\qquad n\geq1.
\label{eq:physical-majorana-lanczos}
\end{equation}
In particular, a uniform Majorana chain, \(t_j=b\), gives
\begin{equation}
b_n=b,\qquad n\geq1,
\label{eq:physical-constant-lanczos}
\end{equation}
in which, this is precisely the constant-hopping chain considered in
Sec.~\ref{sec:constant}.

A uniform Majorana chain also arises from the critical
transverse-field Ising model,
\begin{equation}
H_{\mathrm{Ising}}
=
-h\sum_j Z_j-J\sum_j X_jX_{j+1}.
\label{eq:physical-ising-H}
\end{equation}
Under the Jordan--Wigner transformation, one can choose the
Majorana convention so that the boundary spin operator is the first
Majorana and the Hamiltonian takes the form
\eqref{eq:physical-majorana-H}, with alternating couplings
\begin{equation}
t_{2j}=2h,\qquad
t_{2j+1}=2J.
\label{eq:physical-ising-couplings}
\end{equation}
At the critical point \(h=J\), these couplings are uniform. Setting
\begin{equation}
h=J=\frac{b}{2}
\end{equation}
gives \(t_j=b\), and hence \(b_n=b\) for the Krylov chain generated
by the boundary Majorana.

The boundary spectral measure of the uniform semi-infinite chain is
the semicircle
\begin{equation}
\rho_C(\omega)
=
\frac{1}{2\pi b^2}
\sqrt{4b^2-\omega^2},
\qquad |\omega|\leq2b,
\label{eq:physical-semicircle}
\end{equation}
it is normalized to unity and is the local density of states at the
boundary of the chain. Its orthogonal polynomials are the
appropriately normalized Chebyshev polynomials of the second kind.
Their three-term recurrence has constant off-diagonal coefficients
\(b\). Thus the semicircular spectral measure and the constant
Lanczos tail are two descriptions of the same boundary dynamics.

At finite temperature, the spectral measure depends on the inner
product used to define the Krylov chain. For the Wightman-symmetrized
inner product and the bare seed \(O_0=\gamma_0\), the normalized
measure is
\begin{equation}
\rho_{W,\beta}(\omega)=
\frac{
	\rho_C(\omega)\text{sech}(\beta\omega/2)
}{
	\displaystyle
	\int_{-\infty}^{\infty}
	\rho_C(w)\text{sech}(\beta w/2)\,\dd w
}.
\label{eq:physical-majorana-finiteT}
\end{equation}
The thermal factor changes the measure, so the Lanczos coefficients
of the bare Majorana seed are not, in general, exactly constant at
finite temperature.

One can nevertheless recover the semicircle by changing the seed.
Let \(\mathcal L\) be the Hermitian Liouvillian and define
\begin{equation}
O_\beta
\propto
\left[
\cosh\left(\frac{\beta\mathcal L}{2}\right)
\right]^{1/2}\gamma_0.
\label{eq:physical-dressed-majorana-seed}
\end{equation}
Applying a function \(f(\mathcal L)\) to a seed multiplies its
spectral measure by \(|f(\omega)|^2\). The choice in
Eq.~\eqref{eq:physical-dressed-majorana-seed} therefore multiplies
the finite-temperature measure by \(\cosh(\beta\omega/2)\),
cancelling the thermal factor in
Eq.~\eqref{eq:physical-majorana-finiteT}. After normalization, the
resulting measure is exactly \(\rho_C(\omega)\). Since the
Majorana band is bounded, this function of \(\mathcal L\) is
well-defined for finite \(\beta\). The dressed seed is generally
nonlocal in the original spin variables, but its Krylov chain has
exactly constant Lanczos coefficients.

The constant tail is therefore realized at finite temperature for
this dressed seed, while for the bare boundary Majorana it is exact
at infinite temperature. This distinction is important when
comparing the physical model with the constant-tail dynamics of
Sec.~\ref{sec:constant}. In that section, the Bessel propagator
gives a ballistic front whose characteristic depth is
\begin{equation}
N_{\mathrm{front}}(t)\simeq 2bt.
\label{eq:physical-ising-front}
\end{equation}
The Airy turning-point analysis describes the outer edge of this
front. As shown there, the leading rescaled occupation outside a
moving cut depends on the time-integrated boundary emission
amplitude, rather than on a nontrivial time-resolved filter.

A further possibility is to couple a boundary oscillator to the
Majorana chain and integrate out the Majorana degrees of freedom.
This produces a dressed spectral measure for the oscillator. Its
Lanczos coefficients may have a constant asymptotic tail, but this
does not follow from the constant tail of the uncoupled Majorana
chain. Establishing it requires computing the oscillator's dressed
spectral measure and analyzing its orthogonal-polynomial
recurrence. The calculation would follow the spectral-matching
strategy used for the conformal construction in
Ref.~\cite{Alishahiha2026Conformal}, Sec.~5, with the semicircular local
density of states \(\rho_C\) and its resolvent replacing the
conformal bath data. We leave this oscillator-dressing problem for
future work.

\subsection{Free particle and the square-root hopping tail}

A simple realization of the square-root tail is provided by a free
particle in thermal equilibrium. Consider
\begin{equation}
H=\frac{p^2}{2M},
\qquad
O=\cos(Q_x x),
\label{eq:physical-free-particle}
\end{equation}
where \(Q_x\) is the momentum transfer associated with the operator.
The operator connects momentum eigenstates whose momenta differ by
\(\pm Q_x\). For a transition with momentum transfer \(Q_x\), write
the initial and final momenta as
\(p_{\mathrm{mid}}-Q_x/2\) and
\(p_{\mathrm{mid}}+Q_x/2\), respectively. The energy difference is
then
\begin{equation}
\omega
=
\frac{(p_{\mathrm{mid}}+Q_x/2)^2
	-(p_{\mathrm{mid}}-Q_x/2)^2}{2M}
=
\frac{Q_xp_{\mathrm{mid}}}{M}.
\label{eq:physical-free-particle-energy}
\end{equation}
In the Wightman-symmetrized thermal measure, the weight of this
transition is proportional to the geometric mean of the thermal
weights of its initial and final states. Consequently, its dependence
on the midpoint momentum is
\begin{equation}
\exp\left(-\frac{\beta p_{\mathrm{mid}}^2}{2M}\right).
\end{equation}
The midpoint momentum is therefore Gaussian, with variance
\(M/\beta\). The two momentum-transfer branches give the same
even frequency distribution. Changing variables from
\(p_{\mathrm{mid}}\) to \(\omega\) gives
\begin{equation}
\rho_S(\omega)=
\frac{1}{\sqrt{2\pi}\alpha}
\exp\left(-\frac{\omega^2}{2\alpha^2}\right),
\qquad
\alpha^2=\frac{Q_x^2}{\beta M}.
\label{eq:physical-free-particle-density}
\end{equation}
This is a normalized Gaussian measure with zero mean and variance
\(\alpha^2\). Here we take the continuum thermal limit, so that
momentum is continuous.

The orthogonal polynomials of a Gaussian measure are the Hermite
polynomials. Their three-term recurrence gives the Lanczos
coefficients
\begin{equation}
b_n=\alpha\sqrt n,\qquad n\geq1.
\label{eq:physical-free-particle-lanczos}
\end{equation}
Thus the Krylov chain generated by \(O=\cos(Q_xx)\) is exactly the
Hermite chain studied in Sec.~\ref{sec:hermite}. The parameter
\(\alpha\) sets the propagation scale and is determined by the
momentum transfer, particle mass, and temperature.

The moving-front result of Sec.~\ref{sec:hermite} then gives the
characteristic depth
\begin{equation}
N_{\mathrm{front}}(t)\simeq\alpha^2t^2
=
\frac{Q_x^2}{\beta M}\,t^2.
\label{eq:physical-free-particle-front}
\end{equation}
The Gaussian filter derived in that section has a direct
interpretation in this model: it describes how the boundary
emission history contributes to the occupation front, with temporal
smoothing set by the scale \(\alpha^{-1}\).

The continuum limit is important for this result. In a finite
spatial box, the allowed momenta are discrete, and the transition
frequencies form a discrete set. The spectral measure is then a
sum of discrete contributions rather than the Gaussian density
\eqref{eq:physical-free-particle-density}. Finite-volume dynamics
also exhibits recurrences at sufficiently long times. The exact
Gaussian measure and the square-root Lanczos coefficients above
refer to the continuum thermal problem, before such finite-volume
effects become relevant.

A related realization can be constructed using a linear bosonic
bath. Consider
\begin{equation}
H_B=
\int_0^\infty
\omega\,a_\omega^\dagger a_\omega\,\dd\omega,
\qquad
O_B=
\int_0^\infty
c(\omega)(a_\omega+a_\omega^\dagger)\,\dd\omega,
\label{eq:physical-bosonic-bath}
\end{equation}
with continuum commutation relations
\([a_\omega,a_{\omega'}^\dagger]
=\delta(\omega-\omega')\). Choose the real coupling function to
satisfy
\begin{equation}
c(\omega)^2=
2\mathcal N_\beta
\sinh\left(\frac{\beta\omega}{2}\right)
\rho_S(\omega),
\qquad \omega>0,
\label{eq:physical-bosonic-coupling}
\end{equation}
where \(\rho_S\) is the even Gaussian density in
Eq.~\eqref{eq:physical-free-particle-density}. We use the
Wightman-symmetrized inner product for which a positive-frequency
bosonic mode contributes the thermal factor
\(1/[2\sinh(\beta\omega/2)]\). The normalization is fixed by
\begin{equation}
\mathcal N_\beta=(O_B|O_B)_W.
\label{eq:physical-bosonic-norm}
\end{equation}
With the choice \eqref{eq:physical-bosonic-coupling}, the thermal
factor cancels the hyperbolic sine in the squared coupling. Including
both positive- and negative-frequency contributions, the resulting
normalized spectral measure is
\begin{equation}
\rho_{B,W}(\omega)=\rho_S(\omega).
\label{eq:physical-bosonic-gaussian}
\end{equation}
Equivalently, before normalizing the seed, its spectral weight is
\(\mathcal N_\beta\rho_S(\omega)\). Since \(\rho_S\) is normalized,
the choice of \(\mathcal N_\beta\) in
Eq.~\eqref{eq:physical-bosonic-coupling} makes
\((O_B|O_B)_W=\mathcal N_\beta\), consistently with
Eq.~\eqref{eq:physical-bosonic-norm}. After normalizing the seed,
the Lanczos coefficients are therefore
\begin{equation}
b_n=\alpha\sqrt n,\qquad n\geq1.
\label{eq:physical-bosonic-lanczos}
\end{equation}
The bosonic bath thus provides an explicit continuum environment
with the same square-root Krylov tail as the free-particle example.

The free-particle and bosonic constructions realize the same
spectral measure through different mechanisms. For the free
particle, the Gaussian follows from the thermal distribution of
transition energies. For the bosonic bath, it is engineered through
the frequency dependence of the coupling. Both give the Hermite
Krylov chain and the quadratic front
\eqref{eq:physical-free-particle-front}, with the
Gaussian-filtered occupation profile derived in
Sec.~\ref{sec:hermite}.

\subsection{Boundary-oscillator extensions and the status of the tail}

The preceding examples give exact constant and square-root Krylov
chains for the specified isolated-system seeds. A further question,
more directly related to the shallow-sector setup used throughout
this paper, is whether these tails persist when the physical bath is
coupled to a boundary oscillator.

In this case, the oscillator and bath form a combined system. The
coupling changes the spectral measure seen by the initial operator,
so the Lanczos coefficients must be computed from this dressed
measure. Even if the uncoupled bath has an exactly constant or
square-root tail, the dressed chain need not have the same
coefficients at every depth. The coupling can modify the first few
coefficients and can also affect the subleading behavior at large
Krylov depth.

For a Majorana bath, the starting point is the semicircular local
density of states \(\rho_C(\omega)\), or its finite-temperature
version if the bare Majorana seed is used. One must first integrate
out the Majorana degrees of freedom to obtain the oscillator's
dressed spectral measure. The large-index behavior of the
corresponding Lanczos coefficients can then be determined from the
orthogonal-polynomial recurrence. This is the constant-tail
counterpart of the spectral-matching procedure used in the
conformal setting \cite{Alishahiha2026Conformal}.

For the free-particle or bosonic realization, the same analysis
starts from the Gaussian measure \(\rho_S(\omega)\). Coupling the
oscillator to the bath modifies this measure, and one must determine
whether the resulting recurrence has the asymptotic form
\begin{equation}
b_n=\alpha\sqrt n+o(\sqrt n),
\qquad n\to\infty,
\label{eq:physical-dressed-hermite-asymptotic}
\end{equation}
possibly with an index shift or additional subleading terms. The
Gaussian measure of the uncoupled bath makes this behavior a
natural possibility, but does not establish it for the dressed
oscillator problem.

These extensions are relevant to the occupation-front framework
developed above. If the dressed Lanczos coefficients retain the
same leading tail, then the large-depth propagation may fall into
the same constant- or square-root-hopping regime. The oscillator
and its coupling would then enter through the shallow-sector
dynamics and, in particular, through the boundary amplitude
\(c_b(t)\). Establishing this separation requires an explicit
calculation of the dressed spectral measure and its asymptotic
Lanczos coefficients. We leave this problem for future work rather
than assume that the tail of the uncoupled bath is automatically
preserved after coupling.

\section{Conclusions}
\label{sec:conclusions}

We have studied cumulative-occupation fronts in semi-infinite Krylov chains consisting of a finite shallow sector coupled to an infinite hopping tail. Using the cumulative occupation \(\mathcal{P}_R(t)\) as a probe of the evolving spatial distribution, we derived exact finite-cut representations in terms of the boundary amplitude \(c_b(t)\). These representations preserve the coherence between emissions at different times and provide a common framework for investigating how the asymptotic hopping law governs both the propagation of probability and the retention of information about the shallow-sector dynamics.

The three hopping profiles considered here exhibit distinct asymptotic front dynamics. For the conformal tail, with Lanczos coefficients growing linearly with depth, the natural moving coordinate is \(y=4Ne^{-2\alpha t}\). The limiting occupation profile is governed by an incomplete-gamma function, while its derivative is determined by the squared modulus of an exponentially weighted transform of the boundary amplitude. The early edge is exponentially suppressed, with an algebraic prefactor that depends on the depth of the shallow sector and its internal hopping coefficients.

For the square-root (Hermite) tail, the isolated-tail occupation follows a Poisson distribution, and the front propagates on a quadratic time scale. Its moving-front limit is governed by a Gaussian convolution of the boundary amplitude, with the derivative of the retained cumulative profile given by the negative squared modulus of the filtered amplitude. The early edge exhibits Gaussian suppression with a power-law prefactor that depends on the shallow-sector structure. These results show that, as in the conformal case, the leading front profile retains time-resolved information about the boundary-emission history.

The constant-hopping tail exhibits a qualitatively different behavior. Its front propagates ballistically, and the Bessel propagator admits an Airy turning-point description near the outer edge. In this regime, the probability beyond the cut is of order \(N^{-1/3}\). After rescaling by \(N^{1/3}\), the leading coefficient depends on the boundary history only through the time-integrated amplitude \(\int_0^\infty c_b(s),\mathrm{d}s\). Thus, unlike the conformal and Hermite cases, the leading constant-hopping edge does not retain a time-resolved filter of the source, nor does it produce a nontrivial order-one cumulative profile on this edge scale.

The principal distinctions between the three regimes are summarized in Table~\ref{tab:comparison}. The comparison highlights two complementary aspects of front dynamics: the characteristic scale of propagation and the amount of temporal information about the boundary source retained in the asymptotic profile.
\begin{table}[t]
	\centering
	\begin{tabular}{@{}llll@{}}
		\toprule
		Tail & Lanczos coefficients & Front scale & Limiting behavior \\
		\midrule
		Conformal
		& \(b_j \sim \alpha j\)
		& \(N \sim e^{2\alpha t}\)
		& Incomplete-gamma filter \\
		Hermite
		& \(b_j \sim \alpha\sqrt{j}\)
		& \(N \sim \alpha^2 t^2\)
		& Gaussian filter \\
		Constant
		& \(b_j = \alpha\)
		& \(N \sim 2\alpha t\)
		& Airy edge; integrated source \\
		\bottomrule
	\end{tabular}
	\caption{Comparison of the asymptotic occupation fronts for the three hopping profiles. The conformal and Hermite tails retain time-resolved information about the boundary-emission history through filtered amplitudes, whereas the leading rescaled probability at the constant-hopping edge depends only on the time-integrated boundary amplitude.}
	\label{tab:comparison}
\end{table}
Taken together, these results demonstrate that the asymptotic hopping profile controls not only how rapidly probability reaches large Krylov depth but also how the front encodes the history of its emission. The conformal and Hermite tails preserve temporal information through distinct filtering mechanisms, whereas the constant-hopping tail retains only an integrated measure of the source at leading order. Cumulative occupation therefore provides a complementary probe of Krylov dynamics, resolving aspects of coherent propagation that cannot be inferred from a single moment, such as the mean Krylov depth, alone. Determining whether subleading corrections in the constant-hopping regime recover more detailed information about the boundary source is a natural direction for future work.

Finally, we discussed physical realizations of the hopping profiles considered here. A critical Ising chain yields a uniform Majorana chain and hence a constant Krylov tail for the boundary Majorana at infinite temperature. A thermally distributed free particle and a suitably chosen linear bosonic bath yield Gaussian spectral measures and therefore square-root Hermite tails. These examples connect the asymptotic front dynamics to explicit physical systems. Extending such constructions to boundary oscillators requires a separate analysis of the dressed spectral measure and its associated Lanczos coefficients, which we leave for future work.

\section{Acknowledgments}

The author gratefully acknowledges his profound indebtedness to Prof. Mohsen Alishahiha, to whom the central idea and intellectual origin of this work are entirely attributable. Prof. Alishahiha conceived the project, shaped its conceptual foundation, and generously entrusted its development to the author. Without his insight, generosity, and encouragement, this work would not have been realized. The author also gratefully acknowledges the use of AI-assisted tools for drafting, editing, language refinement, and presentation of this manuscript.


\begin{thebibliography}{99}
	
	
	
	\bibitem{AvdoshkinDymarsky2020}
	A. Avdoshkin and A. Dymarsky,
	Euclidean operator growth and quantum chaos,
	Phys. Rev. Research \textbf{2}, 043234 (2020).
	
\bibitem{Parker2019}
D. E. Parker, X. Cao, A. Avdoshkin, T. Scaffidi, and E. Altman,
``A universal operator growth hypothesis,''
Phys. Rev. X \textbf{9}, 041017 (2019),
arXiv:1812.08657 [cond-mat.stat-mech].
\url{https://arxiv.org/abs/1812.08657}

\bibitem{Nandy2025}
P. Nandy, A. S. Matsoukas-Roubeas, P. Martinez-Azcona, A. Dymarsky, and A. del Campo,
``Quantum dynamics in Krylov space: Methods and applications,''
Phys. Rep. \textbf{1125}, 1 (2025),
arXiv:2405.09628 [quant-ph].
\url{https://arxiv.org/abs/2405.09628}
	
\bibitem{Geometry2022}
P. Caputa, J. M. Magan, and D. Patramanis,
``Geometry of Krylov complexity,''
Phys. Rev. Research \textbf{4}, 013041 (2022),
arXiv:2109.03824 [hep-th].
\url{https://arxiv.org/abs/2109.03824}
	


\bibitem{Alishahiha2023}
Mohsen Alishahiha and Souvik Banerjee,
``A universal approach to Krylov state and operator complexities,''
SciPost Phys. \textbf{15}, 080 (2023),
arXiv:2212.10583 [hep-th].
\url{https://arxiv.org/abs/2212.10583}	
	
	
\bibitem{alishahiha2026krylovdistribution}
Mohsen Alishahiha and Mohammad Javad Vasli,
``Krylov Distribution,''
Phys. Rev. D \textbf{113}, 126004 (2026),
arXiv:2602.06150 [hep-th].
\url{https://arxiv.org/abs/2602.06150}


\bibitem{Alishahiha2025}
Mohsen Alishahiha, Souvik Banerjee, and Mohammad Javad Vasli,
``Krylov complexity as a probe for chaos,''
Eur. Phys. J. C \textbf{85}, 617 (2025),
arXiv:2408.10194 [hep-th].
\url{https://arxiv.org/abs/2408.10194}



\bibitem{alishahiha2026hallsexactuncertaintyrelation}
Mohsen Alishahiha and Souvik Banerjee,
``Hall's Exact Uncertainty Relation and the Geometry of Krylov-Space Operator Dynamics,''
Phys. Rev. A \textbf{114}, 042218 (2026),
arXiv:2512.20359 [quant-ph].
\url{https://arxiv.org/abs/2512.20359}

	

\bibitem{Rabinovici2026}
E. Rabinovici, A. Sanchez-Garrido, R. Shir, and J. Sonner,
``Krylov complexity,''
Rev. Mod. Phys. (accepted 2026),
arXiv:2507.06286 [hep-th].
\url{https://arxiv.org/abs/2507.06286}
	
\bibitem{Alishahiha2026Mpemba}
M. Alishahiha and M. J. Vasli,
``Krylov complexity as a probe of the quantum Mpemba effect,''
Phys. Rev. D \textbf{113}, 046 (2026),
arXiv:2510.14740 [hep-th].
\url{https://arxiv.org/abs/2510.14740}
	

\bibitem{MueckYang2022}
W. Muck and Y. Yang,
``Krylov complexity and orthogonal polynomials,''
Nucl. Phys. B \textbf{984}, 115948 (2022),
arXiv:2205.12815 [hep-th].
\url{https://arxiv.org/abs/2205.12815}

\bibitem{CaputaDatta2021}
P. Caputa and S. Datta,
``Operator growth in 2d CFT,''
J. High Energy Phys. \textbf{12}, 188 (2021),
 J. High Energy Phys. \textbf{09}, 113 (2022),
arXiv:2110.10519 [hep-th].
\url{https://arxiv.org/abs/2110.10519}
	
\bibitem{Lanczos}
C. Lanczos,
``An iteration method for the solution of the eigenvalue problem of linear differential and integral operators,''
J. Res. Natl. Bur. Stand. \textbf{45}, 255 (1950).
\url{https://doi.org/10.6028/jres.045.026}
	
	\bibitem{ViswanathMuller1994}
	V. S. Viswanath and G. M\"uller,
	\textit{The Recursion Method: Application to Many Body Dynamics},
	Lecture Notes in Physics Monographs (Springer, Berlin, 1994).
	

	

	
	
	\bibitem{Barbon2019}
	J. L. F. Barbon, E. Rabinovici, R. Shir, and R. Sinha,
	``On the evolution of operator complexity beyond scrambling,''
	J. High Energy Phys. \textbf{10}, 264 (2019),
	arXiv:1907.05393 [hep-th].
	\url{https://arxiv.org/abs/1907.05393}
	
\bibitem{DymarskySmolkin2021}
A. Dymarsky and M. Smolkin,
``Krylov complexity in conformal field theory,''
Phys. Rev. D \textbf{104}, L081702 (2021),
arXiv:2104.09514 [hep-th].
\url{https://arxiv.org/abs/2104.09514}
	
\bibitem{AvdoshkinDymarsky2024}
A. Avdoshkin, A. Dymarsky, and M. Smolkin,
``Krylov complexity in quantum field theory, and beyond,''
J. High Energy Phys. \textbf{06}, 066 (2024),
arXiv:2212.14429 [hep-th].
\url{https://arxiv.org/abs/2212.14429}
	
	
\bibitem{Rabinovici2025}
E. Rabinovici, A. Sanchez-Garrido, R. Shir, and J. Sonner,
``Krylov Complexity,''
Rev. Mod. Phys. (accepted 14 October 2026),
arXiv:2507.06286 [hep-th].
\url{https://arxiv.org/abs/2507.06286}

\bibitem{JeongPedraza2026}
H.-S. Jeong and J. F. Pedraza,
``Quantum Chaos and Spread of States in Krylov Subspace: A Topical Review,''
arXiv:2608.26825 [hep-th] (2026).
\url{https://arxiv.org/abs/2608.26825}
	
	\bibitem{alishahiha2026scalarspinorrealizationsconformal}
	Mohsen Alishahiha and Souvik Banerjee,
	``Scalar and Spinor Realizations of Conformal Krylov Dynamics in AdS$_2$,''
	arXiv:2612.22356 [hep-th] (2026).
	\url{https://arxiv.org/abs/2612.22356}
	
\bibitem{Fullgraf2026}
M. Fullgraf, J. Wang, J. Gemmer, and S. Kehrein,
``Resonant level model from a Krylov perspective: Lanczos coefficients in a quadratic model,''
Phys. Rev. B \textbf{113}, 184301 (2026),
arXiv:2601.13255 [cond-mat.str-el].
\url{https://arxiv.org/abs/2601.13255}

\bibitem{Chapman2025}
S. Chapman, S. Demulder, D. A. Galante, S. U. Sheorey, and O. Shoval,
``Krylov complexity and chaos in deformed Sachdev-Ye-Kitaev models,''
Phys. Rev. B \textbf{111}, 035141 (2025),
arXiv:2407.09604 [hep-th].
\url{https://arxiv.org/abs/2407.09604}
	
\bibitem{alishahiha2026krylovspacememorycores}
Mohsen Alishahiha and Mohammad Javad Vasli,
``Krylov-Space Memory Cores,''
arXiv:2607.26011 [hep-th] (2026).
\url{https://arxiv.org/abs/2607.26011}
	
	
\bibitem{Chowdhury2026}
A. Chowdhury and A. P. Mahapatra,
``Polynomial initial-state jumps and Christoffel transforms in Krylov complexity,''
arXiv:2607.05294 [hep-th] (2026).
\url{https://arxiv.org/abs/2607.05294}
	
	
\bibitem{Zhang2025wqj}
D.-J. Zhang and D. M. Tong,
``Krylov shadow tomography: Efficient estimation of quantum Fisher information,''
Phys. Rev. Lett. \textbf{134}, 110802 (2025),
arXiv:2503.01697 [quant-ph].
\url{https://arxiv.org/abs/2503.01697}
	
	
\bibitem{Alishahiha2026qzc}
M. Alishahiha, F. T. Tabesh, and M. J. Vasli,
``Krylov distribution and spectral convergence of quantum Fisher information,''
Eur. Phys. J. C \textbf{86}, 1176 (2026),
arXiv:2602.19750 [quant-ph].
\url{https://arxiv.org/abs/2602.19750}
	
\bibitem{Adhikari2026}
K. Adhikari,
``Certified fidelity susceptibility from classical shadows,''
arXiv:2608.24732 [quant-ph] (2026).
\url{https://arxiv.org/abs/2608.24732}
	
	
\bibitem{AlfinitoBeccaria2026}
E. Alfinito and M. Beccaria,
``Krylov correlators in $\mathfrak{sl}(2,\mathbb{R})$ models: exact results and holographic complexity,''
J. High Energy Phys. \textbf{08}, 144 (2026),
arXiv:2605.17550 [hep-th].
\url{https://arxiv.org/abs/2605.17550}
	
\bibitem{Alishahiha2025t}
Mohsen Alishahiha and Mohammad Javad Vasli,
``Thermalization in Krylov basis,''
Eur. Phys. J. C \textbf{85}, 39 (2025),
arXiv:2403.06655 [quant-ph].
\url{https://arxiv.org/abs/2403.06655}
	
	
\bibitem{Vasli2024}
M. J. Vasli, K. Babaei Velni, M. R. Mohammadi Mozaffar, A. Mollabashi, and M. Alishahiha,
``Krylov complexity in Lifshitz-type scalar field theories,''
Eur. Phys. J. C \textbf{84}, 235 (2024),
arXiv:2307.08307 [hep-th].
\url{https://arxiv.org/abs/2307.08307}

	
	
	
	
	\bibitem{Chin2010}
	A. W. Chin, A. Rivas, S. F. Huelga, and M. B. Plenio,
	``Exact mapping between system-reservoir quantum models and semi-infinite discrete chains using orthogonal polynomials,''
	J. Math. Phys. \textbf{51}, 092109 (2010),
	arXiv:1006.4507 [quant-ph].
	\url{https://arxiv.org/abs/1006.4507}
	
	\bibitem{Szego1975}
	G. Szeg\H{o},
	\textit{Orthogonal Polynomials}, 4th ed.
	(American Mathematical Society, Providence, RI, 1975).
	
	\bibitem{DLMF}
	F. W. J. Olver, A. B. Olde Daalhuis, D. W. Lozier, B. I. Schneider,
	R. F. Boisvert, C. W. Clark, B. R. Miller, B. V. Saunders, H. S. Cohl,
	and M. A. McClain, eds.,
	``NIST Digital Library of Mathematical Functions,''
	Release 1.2.8 (2026).
	\url{https://dlmf.nist.gov/}
	
	\bibitem{Alishahiha2026Conformal}
	M. Alishahiha,
	``Coherent release fronts in Krylov chains and thermal AdS$_2$ response,''
	Phys. Rev. D \textbf{114}, 126004 (2026),
	arXiv:2610.01862 [hep-th].
	\url{https://arxiv.org/abs/2610.01862}
	
	
\bibitem{Bhandari2019}
H. Bhandari and P. Durganandini,
``Light-cone and local front dynamics of a single-particle extended quantum walk,''
Phys. Rev. A \textbf{99}, 032313 (2019).
\url{https://doi.org/10.1103/PhysRevA.99.032313}

	
	
\end{thebibliography}
\end{document}